\documentclass{iopjournal}
\usepackage{amsmath,amssymb,bm}
\usepackage{graphicx}
\usepackage{xcolor}
\providecommand{\eref}[1]{(\ref{#1})}
\providecommand{\Eref}[1]{Equation~(\ref{#1})}
\providecommand{\fref}[1]{figure~\ref{#1}}
\providecommand{\Fref}[1]{Figure~\ref{#1}}

\newcommand{\dmu}{\Delta\mu}
\newcommand{\Sig}{\Sigma}
\newcommand{\SigCG}{\Sigma_{\rm CG}}
\newcommand{\vel}{c}
\renewcommand{\vec}[1]{\bm{#1}}
\usepackage[numbers,sort&compress]{natbib}

\begin{document}
	
	\articletype{Paper}
	
	\title{Nonreciprocal travelling states lower dissipation in a thermodynamically consistent model of chemotactic active matter}
	
	\author{Uddhav Venkatesh$^1$ and Jaime Agudo-Canalejo$^{1,*}$\orcid{0000-0001-9677-6054}}
	
	\affil{$^1$Department of Physics and Astronomy, University College London, London, United Kingdom}
	
	\affil{$^*$Author to whom any correspondence should be addressed.}
	
	\email{j.agudo-canalejo@ucl.ac.uk}
	

	\begin{abstract}
		Continuum theories of nonreciprocal active matter, such as the nonreciprocal Cahn-Hilliard model, are typically formulated phenomenologically, and their irreversibility can only be quantified through the informational entropy production of the coarse-grained fields. Here we introduce a fully thermodynamically consistent continuum model of two catalytically active species (enzymes) that interconvert a substrate and a product, with all transport fluxes following from an ideal mixing free energy and a symmetric Onsager matrix, and all reactions obeying local detailed balance with respect to a chemostatted fuel. The only source of activity is the chemical potential difference $\Delta\mu$ that drives catalysis. We show that, upon eliminating the substrate and product, the model reduces at long wavelengths to a nonreciprocal two-field theory whose instability criterion coincides with known minimal models of chemically interacting particles in an appropriate limit, and whose nonreciprocal coupling is proportional to $\tanh(\Delta\mu/2)$. Numerical phase diagrams reproduce aggregated, core-shell, separated and travelling morphologies. Because the theory is fully thermodynamically consistent, we can compute the total entropy production, resolved in space and into transport and reaction contributions. We find that the drift (parity-breaking) bifurcation from static to travelling states, which is a critical exceptional point, systematically \emph{lowers} the total dissipation, by up to about 50\% for asymmetric enzymes in large systems. At the same bifurcation, the informational entropy production of the coarse-grained enzyme fields (which is a lower bound on the total entropy production) rises from zero but remains a negligible fraction of the total entropy production. The reduction in entropy production is of chemical origin: chase-and-run motion separates the two enzymes and slows the catalytic cycle that powers the system. Our work thus shows that irreversibility measured on the active fields and the true thermodynamic cost of activity can respond in opposite directions to the emergence of collective motion.
	\end{abstract}
	
	%=====================================================================
	\section{Introduction}
	%=====================================================================
	
	Nonreciprocal interactions, which violate Newton's third law at the level of effective interactions, are ubiquitous in active and living matter~\cite{Soto2014,Ivlev2015,AgudoCanalejo2019,Saha2020,You2020,Fruchart2021}. They can arise when the interaction between two agents is mediated by a nonequilibrium environment. A paradigmatic example is chemically active particles, such as enzymes, catalytic colloids, bacteria or cells, that produce or consume a chemical and respond to its gradients by chemotaxis or phoresis~\cite{Golestanian2019Les,Soto2014,AgudoCanalejo2019,Zhao2018,Ouazan2023}. A particle of species $i$ with activity $\alpha_i$ (producer or consumer) and mobility $\mu_i$ (attracted to or repelled by the chemical) responds to a particle of species $j$ with velocity $\propto -\mu_i\alpha_j$, so that the interaction between unlike species is nonreciprocal whenever $\mu_i\alpha_j\neq\mu_j\alpha_i$~\cite{Soto2014,AgudoCanalejo2019}. In mixtures, these interactions produce a wealth of active phase separation phenomena, including aggregation into clusters of nontrivial stoichiometry, separation into distinct clusters, and spontaneously self-propelled clusters in which one species chases another~\cite{AgudoCanalejo2019}.
	
	At the continuum level, the generic description of conserved scalar mixtures with nonreciprocal couplings is the nonreciprocal Cahn--Hilliard (NRCH) model~\cite{Saha2020,You2020,FrohoffHulsmann2021}, which shows static demixed phases and travelling waves, connected by parity--time (PT) symmetry breaking transitions through critical exceptional points~\cite{Fruchart2021,Saha2020,Suchanek2023PRL}. The NRCH model also emerges as a universal amplitude equation near conserved-Hopf instabilities~\cite{FrohoffHulsmann2023}. Because nonreciprocity breaks detailed balance, a natural question is how much entropy these systems produce and how this changes across the transition from static to travelling states. This question has recently been addressed for the NRCH model by computing its \emph{informational} entropy production rate (IEPR), i.e.\ the Kullback--Leibler divergence rate between forward and time-reversed path probabilities of the coarse-grained fields~\cite{Alston2023,Suchanek2023PRL,Suchanek2023PREa,Suchanek2023PREb}. These works found that the IEPR surges near the static--travelling transition and, in the travelling phase, is dominated by a contribution proportional to the square of the travelling speed divided by the noise strength, so that irreversibility is maximal in the moving state~\cite{Alston2023,Suchanek2023PREb}.
	
	It is well appreciated, however, that the IEPR of a phenomenological field theory is in general \emph{not} the thermodynamic entropy production (or energy dissipation) of the underlying physical system~\cite{Nardini2017,Markovich2021,Pruessner2022,Dinelli2023,Alston2023}. Field theories of active matter are usually not derived from an underlying thermodynamically consistent description, and the processes that power the activity (for chemically active particles, the catalytic consumption of fuel) are not represented. As Alston \emph{et al.} note, for such continuum descriptions no direct connection can be made between time-reversal-symmetry breaking and the rate of microscopic energy dissipation~\cite{Alston2023}. Relatedly, Suchanek \emph{et al.} suggested complementing the NRCH model with a field that fuels the irreversibility, within a thermodynamic embedding~\cite{Suchanek2023PREb,Markovich2021}.
	
	In this paper we provide exactly such a construction for a fully defined model of chemically active matter. We formulate a continuum model of two enzymes $A$ and $B$ that interconvert a substrate $S$ and a product $P$, in which (i) all transport fluxes are derived from an ideal mixing free energy and a symmetric, positive semi-definite Onsager matrix, (ii) all reactions obey local detailed balance, and (iii) the only nonequilibrium ingredient is a chemostatted fuel that supplies a chemical potential difference $\dmu$ to each catalytic step. The model builds on recent work on catalysis-induced phase separation~\cite{Cotton2022} and can be seen as a thermodynamically consistent version of the minimal model of chemically interacting particles of Ref.~\cite{AgudoCanalejo2019}. Because it is thermodynamically consistent, the total entropy production (local and global, and additionally split into transport and reaction contributions) is uniquely defined and obeys an exact balance with the free energy and the chemical work done by the fuel.
	
	Our main findings are as follows. First, eliminating substrate and product, the enzyme dynamics reduces exactly at long wavelengths to a nonreciprocal two-field theory of NRCH type. Its instability criterion coincides with that of Ref.~\cite{AgudoCanalejo2019},  with the reaction-induced screening of Ref.~\cite{OuazanReboul2021}. Its nonreciprocal coupling is $\propto\tanh(\dmu/2)$, and thus vanishes at equilibrium. Second, the numerical phase diagrams of producer--consumer and producer--producer mixtures reproduce the morphologies of Ref.~\cite{AgudoCanalejo2019}. Third, we show that static clusters lose stability to self-propelled ones through a drift pitchfork bifurcation, which is a critical exceptional point (CEP) in the sense of Refs.~\cite{Fruchart2021,Suchanek2023PRL}. Finally, and most strikingly, we find that the travelling states \emph{dissipate less} than the static states from which they bifurcate. The reduction is small for identical enzymes but reaches about $50\%$ for enzymes of different size in large systems. Meanwhile the IEPR of the coarse-grained enzyme fields, which we show is a rigorous lower bound on the true dissipation, rises from zero as expected from the NRCH results~\cite{Alston2023,Suchanek2023PRL,Suchanek2023PREa,Suchanek2023PREb}, but remains negligible compared to the total entropy production. Irreversibility of the active fields and the thermodynamic cost of activity can thus respond in opposite directions to the onset of collective motion.
	
	The paper is organised as follows. Section~\ref{sec:model} introduces the model and its thermodynamics. Section~\ref{sec:cg} derives the coarse-grained two-field theory of the enzymes and the linear stability of the homogeneous state, and Section~\ref{sec:compare} compares this theory with the minimal model of chemically interacting particles of Ref.~\cite{AgudoCanalejo2019} and with the NRCH model, and defines the informational entropy production of the coarse-grained theory. Section~\ref{sec:phase} presents the phase diagrams and morphologies and Section~\ref{sec:travel} the drift bifurcation. Finally, Section~\ref{sec:epr} discusses the entropy production of static and travelling states and its comparison with the informational entropy production, followed by concluding remarks in Section~\ref{sec:disc}.
	
	%=====================================================================
	\section{Model and thermodynamics}\label{sec:model}
	%=====================================================================
	
	\begin{figure}
		\centering
		\includegraphics[width=\textwidth]{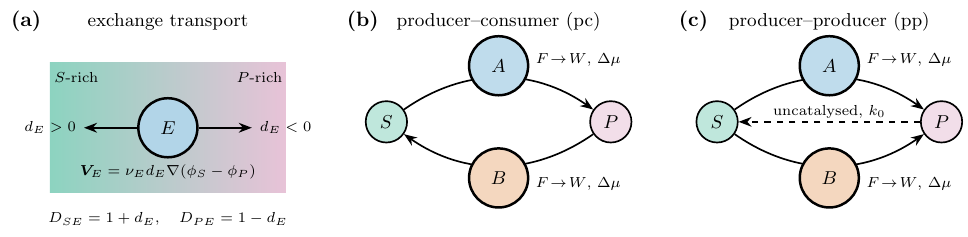}
		\caption{Description of the model. (a)~Transport: Enzyme $E$ exchanges positions with substrate and product molecules at different rates, $D_{SE}=1+d_E$ and $D_{PE}=1-d_E$. This produces a chemotactic drift up the substrate ($d_E>0$) or product ($d_E<0$) gradient within a thermodynamically consistent (Onsager) description. (b)~Producer--consumer network: enzyme $A$ converts substrate $S$ into product $P$ while enzyme $B$ converts it back. Each catalytic step is coupled to the conversion of a chemostatted fuel $F$ into waste $W$, releasing a free energy $\Delta\mu$. (c)~Producer--producer network: both enzymes convert $S$ into $P$ using fuel, while $P$ relaxes back to $S$ by an uncatalysed reaction. }
		\label{fig:schematic}
	\end{figure}
	
	\subsection{Free energy and transport}
	
	We consider a mixture of four species $i\in\{A,B,S,P\}$ with local volume fractions $\phi_i(\vec{x},t)$, corresponding to two enzymes $A$ and $B$, and the substrate $S$ and product $P$ of the reactions they catalyse. The mixture is incompressible, with $\sum_i\phi_i=1$. Any solvent species is implicitly absorbed into $S$ and $P$, while fuel and waste species are assumed to be held at fixed chemical potential by chemostats, see below. Species $i$ has molecular volume $\nu_i v_0$, and we use $v_0$ as the unit of volume and $k_BT$ as the unit of energy. Below, we use $\nu_S=\nu_P=1$ and $\nu_A=\nu_B=100$ unless stated otherwise. We take the simplest free energy compatible with these ingredients, an ideal (Flory-type) mixing free energy
	\begin{equation}
		F[\{\phi_i\}] = \frac{k_BT}{v_0}\int {\rm d}\vec{x}\,\sum_i \frac{\phi_i}{\nu_i}\left(\ln\phi_i+\varepsilon_i-1\right),\label{eq:F}
	\end{equation}
	with internal energies $\varepsilon_i$. The exchange chemical potential per molecule is $\mu_i=\ln\phi_i+\varepsilon_i$. Crucially, \eref{eq:F} contains no interactions, so any steady state at equilibrium is homogeneous: all structure formation below is driven by catalytic activity.
	
	Transport is described by linear irreversible thermodynamics for an incompressible multicomponent mixture. The volume flux of species $i$ is
	\begin{equation}
		\vec{J}_i = -\sum_{j\neq i}\Gamma_{ij}\,\phi_i\phi_j\left(\frac{\nabla\mu_i}{\nu_i}-\frac{\nabla\mu_j}{\nu_j}\right),\label{eq:J}
	\end{equation}
	with a symmetric matrix of nonnegative exchange coefficients $\Gamma_{ij}=\Gamma_{ji}$. \Eref{eq:J} is of the Onsager form $\vec{J}_i=-\sum_jL_{ij}\nabla(\mu_j/\nu_j)$ with $L_{ij}=\delta_{ij}\sum_{k}\Gamma_{ik}\phi_i\phi_k-\Gamma_{ij}\phi_i\phi_j$, where $L$ is symmetric, positive semidefinite, and has the null vector $(1,1,1,1)$. Hence $\sum_i\vec{J}_i=0$, implying that incompressibility is automatically preserved, and any pressure-like contribution to the chemical potentials drops out. \Eref{eq:J} is the continuum limit of a lattice model in which neighbouring molecules of species $i$ and $j$ exchange positions at rates set by $\Gamma_{ij}$~\cite{Kehr1989,Burger2010,Hopf2022,Noureen2023}.
	Inserting the ideal chemical potentials gives a cross-diffusion form,
	\begin{equation}
		\vec{J}_i = -\sum_{j\neq i}\left(D_{ji}\,\phi_j\nabla\phi_i-D_{ij}\,\phi_i\nabla\phi_j\right),\qquad D_{ji}=\Gamma_{ij}/\nu_i,\label{eq:Jcross}
	\end{equation}
	where $D_{ji}$ is the diffusivity of $i$ in a background of $j$, and Onsager symmetry implies $D_{ij}=(\nu_i/\nu_j)D_{ji}$. We parametrise the enzyme--substrate and enzyme--product exchange as
	\begin{equation}
		D_{SE}=1+d_E,\qquad D_{PE}=1-d_E,\qquad E\in\{A,B\},\label{eq:dE}
	\end{equation}
	with $|d_E|<1$, and set $D_{BA}=D_{PS}=1$, which fixes the unit of time. The parameter $d_E$ measures how much faster enzyme $E$ diffuses through substrate than through product. The significance of this parameter becomes clear when we write the enzyme flux using $\psi\equiv\phi_P-\phi_S$ and $s\equiv\phi_S+\phi_P=1-\phi_A-\phi_B$:
	\begin{equation}
		\vec{J}_A = -\left(s-d_A\psi+D_{BA}\phi_B+\nu_A\phi_A\right)\nabla\phi_A-\nu_A\phi_A\left(1-\frac{D_{BA}}{\nu_B}\right)\nabla\phi_B-\nu_A d_A\,\phi_A\nabla\psi ,\label{eq:JA}
	\end{equation}
	and similarly for $B$. The last term is a drift with velocity $-\nu_Ad_A\nabla\psi$. Therefore, for $d_A>0$ ($d_A<0$) the enzyme moves up the substrate (product) gradient, i.e.\ it is chemotactic or phoretic towards the substrate (product), see \fref{fig:schematic}(a). This chemotactic mobility is enhanced by the size ratio $\nu_A$, as for diffusiophoresis of large solutes in a mixture of small ones.
	Importantly, chemotaxis enters here through the Onsager matrix, not through an interaction energy, and therefore cannot by itself drive structure formation at equilibrium.
	
	\subsection{Reactions and chemostatted fuel}
	
	Each enzyme catalyses the interconversion of $S$ and $P$, coupled to the conversion of a fuel into waste, whose chemical potentials are held fixed by chemostats. Their difference $\dmu_E>0$ is the free energy supplied per catalytic event. We consider two reaction networks, following Ref.~\cite{AgudoCanalejo2019}:
	\begin{itemize}
		\item \emph{Producer--consumer} (pc), see \fref{fig:schematic}(b): $A$ catalyses $S\to P$ and $B$ catalyses $P\to S$, each driven by fuel. Taking $P$ as the ``chemical'' of Ref.~\cite{AgudoCanalejo2019}, $A$ is a producer and $B$ a consumer. Here $\varepsilon_S=\varepsilon_P=0$.
		\item \emph{Producer--producer} (pp), see \fref{fig:schematic}(c): both enzymes catalyse $S\to P$ driven by fuel, while $P$ relaxes back to $S$ by an uncatalysed, undriven reaction with rate $k_0$. Here $\varepsilon_S-\varepsilon_P=-5$, so that $P$ is the high-energy species.
	\end{itemize}
	We label each reaction $\rho$ by its catalyst $E_\rho$, i.e.\ $\rho\in\{A,B\}$ for the catalysed reactions and $\rho=0$ for the uncatalysed one. Every reaction interconverts $S$ and $P$, and we denote by $r_\rho$ and $p_\rho$ its reactant and product, and let $\sigma_\rho=+1$ if it converts $S$ into $P$ and $\sigma_\rho=-1$ if it converts $P$ into $S$. Thus, $\sigma_A=-\sigma_B=1$ for pc, and $\sigma_A=\sigma_B=-\sigma_0=1$ for pp. The net rate of reaction $\rho$ is
	\begin{equation}
		R_\rho = k_\rho\,\phi_{E_\rho}\left(\phi_{r_\rho}-\gamma_\rho\,\phi_{p_\rho}\right),\qquad \gamma_\rho=e^{\varepsilon_{p_\rho}-\varepsilon_{r_\rho}-\dmu_\rho},\label{eq:R}
	\end{equation}
	with $\phi_{E_0}\equiv1$ for the uncatalysed reaction. Here $\gamma_\rho$ is the ratio of backward to forward rate constants, which ensures local detailed balance, $\ln(R^+_\rho/R^-_\rho)=\mu_{r_\rho}-\mu_{p_\rho}+\dmu_\rho$. The full dynamics is
	\begin{equation}
		\partial_t\phi_E=-\nabla\cdot\vec{J}_E,\qquad \partial_t\phi_S=-\nabla\cdot\vec{J}_S-\sum_\rho\sigma_\rho R_\rho,\qquad \partial_t\phi_P=-\nabla\cdot\vec{J}_P+\sum_\rho\sigma_\rho R_\rho .\label{eq:dyn}
	\end{equation}
	Unless stated otherwise we use $k_A=k_B=1$ and $\dmu_A=\dmu_B\equiv\dmu=10$ for the catalysed reactions; $k_0=0.01$ and $\dmu_0=0$ for the uncatalysed reaction; mean enzyme volume fractions $\bar\phi_A=\bar\phi_B=\bar\phi=0.01$; and periodic boundary conditions in one dimension on a domain of length $L=128$.
	
	\subsection{Entropy production and energy balance}
	
	Because transport and reactions are each of gradient (Onsager) and detailed-balanced form, the entropy production rate density (in units of $\tau=k_B/v_0$ per unit time) is the sum of two nonnegative contributions, one representing diffusion and the other reaction, given by
	\begin{eqnarray}
		\sigma_{\rm diff}(\vec{x}) &= -\sum_i\vec{J}_i\cdot\nabla\frac{\mu_i}{\nu_i} = \sum_{i<j}\Gamma_{ij}\phi_i\phi_j\left(\frac{\nabla\mu_i}{\nu_i}-\frac{\nabla\mu_j}{\nu_j}\right)^2\geq0,\label{eq:sdiff}\\
		\sigma_{\rm rxn}(\vec{x}) &= \sum_\rho\left(R_\rho^+-R^-_\rho\right)\ln\frac{R^+_\rho}{R^-_\rho} = \sum_\rho R_\rho\left(\mu_{r_\rho}-\mu_{p_\rho}+\dmu_\rho\right)\geq0.\label{eq:srxn}
	\end{eqnarray}
	Integrating, the total entropy production rate is $\Sig=\Sig_{\rm diff}+\Sig_{\rm rxn} \geq0$ with $\Sig_{\rm diff,rxn}=\int{\rm d}\vec{x}\,\sigma_{\rm diff,rxn}$, and the free energy obeys the exact balance
	\begin{equation}
		\frac{{\rm d}F}{{\rm d}t} = -\Sig+\dot W,\qquad \dot W = \sum_\rho\dmu_\rho\int{\rm d}\vec{x}\,R_\rho ,\label{eq:balance}
	\end{equation}
	where $\dot W$ is the chemical work per unit time supplied by the chemostats~\cite{Rao2016,Falasco2018,Avanzini2024}. At equilibrium ($\dmu_\rho=0$), $F$ is a Lyapunov function and the unique steady state is homogeneous. In any nonequilibrium steady state, whether static or travelling with constant shape, $F$ is constant (in the comoving frame for travelling states), and therefore
	\begin{equation}
		\Sig = \dot W = \sum_\rho \dmu_\rho\,\mathcal{T}_\rho ,\qquad \mathcal{T}_\rho=\int{\rm d}\vec{x}\,R_\rho .\label{eq:SigW}
	\end{equation}
	The total dissipation is therefore the fuel drive times the net catalytic turnover, as for any steady state of a chemostatted reaction network, in which the entropy production is the sum over cycles of affinity times cycle current~\cite{Hill1989,Schnakenberg1976,Rao2016}.
	Any change of the dissipation between steady states is therefore a change of the rate at which the catalytic cycle $S\to P\to S$ runs.

	\subsection{Numerical methods}
	
	We solve \eref{eq:dyn} in one dimension with a conservative finite-volume scheme, see Appendix~\ref{app:num}. The scheme admits an exact discrete version of the balance~\eref{eq:balance}, which we verify in all simulations. Time integration uses an implicit variable-order method with an analytical Jacobian.
	Steady and travelling states are additionally computed directly by Newton's method (in the comoving frame for travelling states) and continued in parameter space, with their linear stability obtained from the spectrum of the Jacobian.
	
	%=====================================================================
	\section{Coarse-grained enzyme dynamics}\label{sec:cg}
	%=====================================================================

	On length scales larger than a reaction--diffusion length, substrate and product are slaved to local reaction balance, and the dynamics reduces to the two enzyme fields. In this section we carry out this reduction for both reaction networks and analyse the linear stability of the homogeneous state.

	\subsection{Elimination of substrate and product}

	The enzyme fluxes~\eref{eq:JA} depend on $S$ and $P$ only through $s=\phi_S+\phi_P=1-\phi_A-\phi_B$, which is set by the enzymes, and through the product--substrate imbalance $\psi=\phi_P-\phi_S$. Writing $\phi_{S,P}=(s\mp\psi)/2$ in~\eref{eq:R}, each reaction converts substrate into product at the net rate $\sigma_\rho R_\rho=\frac12k_\rho\phi_{E_\rho}[\sigma_\rho(1-\gamma_\rho)s-(1+\gamma_\rho)\psi]$, and~\eref{eq:dyn} gives
	\begin{equation}
		\partial_t\psi=-\nabla\cdot(\vec J_P-\vec J_S)+\sum_\rho k_\rho\phi_{E_\rho}\left[\sigma_\rho(1-\gamma_\rho)\,s-(1+\gamma_\rho)\,\psi\right].\label{eq:psi}
	\end{equation}
	The reactions relax $\psi$ at the rate $K=\sum_\rho k_\rho\phi_{E_\rho}(1+\gamma_\rho)$, which is $K=(1+e^{-\dmu})(k_A\phi_A+k_B\phi_B)$ for the pc network. On length scales larger than the reaction--diffusion length $\ell=(D_\psi/K)^{1/2}$, with $D_\psi$ the effective diffusivity of $\psi$, $\psi$ is therefore slaved to local reaction balance,
	\begin{equation}
		\psi\simeq\Psi(\phi_A,\phi_B)=\frac{s}{K}\sum_\rho\sigma_\rho k_\rho\phi_{E_\rho}(1-\gamma_\rho).\label{eq:Psigen}
	\end{equation}
	For the pc network, with $\gamma_A=\gamma_B=e^{-\dmu}$, this reads
	\begin{equation}
		\Psi(\phi_A,\phi_B)=s\tanh\frac{\dmu}{2}\,\frac{k_A\phi_A-k_B\phi_B}{k_A\phi_A+k_B\phi_B}.\label{eq:Psi}
	\end{equation}
	Substituting $\Psi$ into~\eref{eq:JA} yields a closed, nonlinear two-field theory for the enzymes alone,
	\begin{equation}
		\partial_t\phi_E=\nabla\cdot\left[\sum_{E'}\mathcal{D}_{EE'}(\phi)\nabla\phi_{E'}+\nu_Ed_E\,\phi_E\nabla\Psi(\phi_A,\phi_B)\right],\qquad E,E'\in\{A,B\},\label{eq:cg}
	\end{equation}
	where $\mathcal{D}_{EE'}$ collects the diffusive and excluded-volume terms of~\eref{eq:JA}. Finite-wavelength corrections associated with the reaction–diffusion length generate fourth-order gradient terms of Cahn–Hilliard type. Related reductions of reacting or chemically active mixtures to Cahn--Hilliard-type, Active Model B+ and nonreciprocal Cahn--Hilliard dynamics have recently been obtained in several settings~\cite{Weyer2023,Tucci2024,Robinson2025,Meyberg2026,Rasshofer2026,Ilker2026,Pisegna2026}.

	\subsection{Linear stability of the homogeneous state}\label{sec:lsa}

	We linearise~\eref{eq:cg} about the homogeneous state $(\bar\phi_A,\bar\phi_B)$, with $\bar s=1-\bar\phi_A-\bar\phi_B$ and $\bar\psi=\Psi(\bar\phi_A,\bar\phi_B)$, and evaluate $K$ in this state. At long wavelengths, $\partial_t\delta\phi_E=\nabla\cdot\sum_{E'}M_{EE'}\nabla\delta\phi_{E'}$, with the mobility matrix
	\begin{equation}
		M=M^0+K^{-1}\,\vec m\,\vec\alpha^{\rm T},\label{eq:M}
	\end{equation}
	which contains a passive part $M^0$, the only one that survives at equilibrium, and a chemotactic part, which contributes to both the reciprocal and the nonreciprocal couplings between the enzymes (Sec.~\ref{sec:nrch}). This chemotactic part is the product of two vectors. The first, $m_E=\nu_Ed_E\bar\phi_E$, is the chemotactic response of enzyme $E$ to gradients of $\psi$ [last term of~\eref{eq:JA}]. The second,
	\begin{equation}
		\alpha_E=k_E\left[\sigma_E(1-\gamma_E)\,\bar s-(1+\gamma_E)\,\bar\psi\right]=\frac{2\sigma_ER_E}{\bar\phi_E},\label{eq:alpha}
	\end{equation}
	is the catalytic activity of enzyme $E$.
	%: the net rate per unit volume fraction at which it converts substrate into product in the homogeneous state, counted as the rate of change of $\phi_P-\phi_S$.
	A fluctuation $\delta\phi_{E'}$ shifts the local reaction balance by $\delta\psi=(\alpha_{E'}/K - \bar\psi/{\bar s})\delta\phi_{E'}$ (where the second contribution arises from incompressibility and is absorbed into $M^0$), and the enzymes respond to the resulting gradient chemotactically. The passive part, which derives from the ideal mixing free energy and has positive eigenvalues (Sec.~\ref{sec:nrch}), is given by
	\begin{equation}
		M^0_{EE}=\bar s-d_E\bar\psi+D_{E'E}\bar\phi_{E'}+\nu_E\bar\phi_E\left(1-\frac{d_E\bar\psi}{\bar s}\right),\qquad
		M^0_{EE'}=\bar\phi_E\left[\nu_E\left(1-\frac{d_E\bar\psi}{\bar s}\right)-D_{EE'}\right],\label{eq:Mr}
	\end{equation}
	with $E'\neq E$.
	%Equations~\eref{eq:M} and~\eref{eq:Mr} are exact: they agree with the long-wavelength limit of the full four-field linear stability analysis to relative precision $10^{-9}$ for arbitrary parameters of both networks.

	Perturbations of wavenumber $q$ grow at rates $-q^2\lambda$, with $\lambda$ the eigenvalues of $M$. The homogeneous state loses stability either when a real eigenvalue crosses zero (stationary instability, $\det M=0$ with ${\rm tr}\,M>0$), or when a complex conjugate pair crosses the imaginary axis (oscillatory instability, ${\rm tr}\,M=0$ with $\det M>0$). Complex eigenvalues require nonreciprocal coupling (see Sec.~\ref{sec:nrch}). Because the chemotactic part of $M$ has rank one, $\det M=\det M^0\,[1+K^{-1}\vec\alpha^{\rm T}(M^0)^{-1}\vec m]$ and ${\rm tr}\,M={\rm tr}\,M^0+K^{-1}\vec\alpha\cdot\vec m$. The stationary instability condition can therefore be written as
	\begin{equation}
		\vec\alpha^{\rm T}(M^0)^{-1}\vec m<-K.\label{eq:instab}
	\end{equation}
	These instability conditions are exact, and coincide with the long-wavelength limit of the full four-field linear stability analysis.

	At equilibrium ($\dmu_\rho=0$), every reaction is balanced in the homogeneous state, $R_\rho=0$, so that $\alpha_E=0$ by~\eref{eq:alpha} and $M=M^0$: the homogeneous state is stable, as required by the absence of interactions in~\eref{eq:F}. Out of equilibrium, the activities are proportional to the thermodynamic driving force near equilibrium, whereas the relaxation rate $K$ remains finite. The chemotactic coupling needed for instability therefore diverges as equilibrium is approached. For instance, for identical pc enzymes at equal composition,
	Equation~\eref{eq:instab}  becomes
	\begin{equation}
		d_B-d_A>\frac{2}{\nu\,\bar s\tanh(\dmu/2)}.\label{eq:spinodal}
	\end{equation}
	At strong drive ($\dmu\gg1$) and dilute enzyme concentrations ($\bar \phi\to 0$, $\bar s = 1 - 2\bar \phi \to 1$), the spinodal becomes $d_B-d_A\simeq 2/\nu$, and approaches $d_B \simeq d_A$ for large enzymes ($\nu\gg 1$). These conditions are approximately satisfied in our typical simulation parameters ($\dmu=10$, $\nu=100$, $\bar\phi=0.01$). Close to equilibrium, on the other hand, the right hand side of \eqref{eq:spinodal} diverges as $\dmu\to0$ and the instability cannot take place.

	%=====================================================================
	\section{Comparison with previous models}\label{sec:compare}
	%=====================================================================

	\subsection{Chemically interacting particles}\label{sec:acg}

	The minimal model of chemically interacting particles of Ref.~\cite{AgudoCanalejo2019} describes particle densities $\rho_i$ that drift in the gradient of a chemical of concentration $c$ and produce or consume it,
	\begin{equation}
		\partial_t\rho_i=\nabla\cdot\left[D_i\nabla\rho_i+\mu_i\rho_i\nabla c\right],\qquad \partial_tc=D_c\nabla^2c+\sum_i\alpha_i\rho_i,\label{eq:acg}
	\end{equation}
	with chemotactic mobilities $\mu_i$ ($\mu_i<0$: attraction to the chemical) and activities $\alpha_i$ ($\alpha_i>0$: production). With the chemical treated quasi-statically, the homogeneous state is unstable at long wavelengths when $\sum_i\mu_i\alpha_i\rho_{0,i}<0$. Ouazan-Reboul et al.~\cite{OuazanReboul2021} showed that if the activities depend on the chemical, $\alpha_i(c)$, or if the chemical decays at a rate $\kappa$, the chemically mediated interactions are screened, with screening parameter $\eta=-\sum_i\rho_{0,i}\,\partial_c\alpha_i+\kappa$. For equal diffusivities $D_i=D$ the instability criterion then becomes $\sum_i\mu_i\alpha_i\rho_{0,i}<-\eta D$.

	The chemotactic part of the theory of Sec.~\ref{sec:cg} maps exactly onto this model. We identify the chemical with the product excess $\psi=\phi_P-\phi_S$, and the particle densities with the enzyme volume fractions, $\rho_i\to\phi_E$. The drift term of~\eref{eq:JA} then reads $-\mu_E\phi_E\nabla\psi$, with chemotactic mobility $\mu_E=\nu_Ed_E$, so that $m_E=\mu_E\bar\phi_E$. By~\eref{eq:psi}, each enzyme produces the chemical at the rate $\alpha_E(\psi)\phi_E$, with $\alpha_E(\psi)=k_E[\sigma_E(1-\gamma_E)s-(1+\gamma_E)\psi]$, whose value in the homogeneous state is the activity~\eref{eq:alpha}. In the pc network, $A$ is a producer ($\alpha_A>0$) and $B$ a consumer ($\alpha_B<0$); in the pp network both are producers, and the uncatalysed reaction acts as a decay of the chemical with $\kappa=k_0(1+\gamma_0)$. The screening parameter is therefore $\eta=\sum_E\bar\phi_Ek_E(1+\gamma_E)+\kappa=K$. If $M^0$ is replaced by a scalar diffusivity $D$, then the instability condition~\eqref{eq:instab} becomes
	\begin{equation}
		\sum_E\mu_E\alpha_E\bar\phi_E<-KD.\label{eq:instabacg}
	\end{equation}
	The interaction networks of the four quadrants of the $(d_A,d_B)$ plane, and hence the phase diagrams are expected to follow those of Ref.~\cite{AgudoCanalejo2019} with $d_E$ playing the role of $\mu_E$ (see Sec.~\ref{sec:phase}).

	The thermodynamically consistent theory differs from these models in three respects. First, screening is unavoidable: every mass-action catalytic rate depends on the concentration of its reactant and, through the reverse reaction, on that of its product, so that $K>0$ and the instability always has a finite threshold. The unscreened criterion of Ref.~\cite{AgudoCanalejo2019} is recovered only effectively, in appropriate limits such that $|\vec\alpha^{\rm T}(M^0)^{-1}\vec m|\gg K$. Second, the activities are not free parameters. They are fixed by the reaction kinetics and vanish at equilibrium while the screening $K$ does not, such that phase separation becomes impossible as $\dmu\to0$ (Sec.~\ref{sec:lsa}). Third, $M^0$ is a full matrix rather than a scalar, because of cross-diffusion and excluded volume. As for the particles of different diffusivities considered in Ref.~\cite{OuazanReboul2021}, this allows oscillatory instabilities.

	\subsection{Nonreciprocal Cahn--Hilliard model}\label{sec:nrch}

	To expose the nonreciprocal structure of the coarse-grained theory, we write $M=\Lambda H$, where $\Lambda$ is the enzyme block of the Onsager matrix of~\eref{eq:J} in the homogeneous state,
	\begin{equation}
		\Lambda_{EE}=\bar\phi_E\left[\nu_E(\bar s-d_E\bar\psi)+\Gamma_{AB}\bar\phi_{E'}\right],\qquad \Lambda_{AB}=\Lambda_{BA}=-\Gamma_{AB}\bar\phi_A\bar\phi_B,
	\end{equation}
	with $\Gamma_{AB}=\nu_AD_{BA}$, and $H=\Lambda^{-1}M$ plays the role of a Hessian. The passive part $M^0$ of $M$ gives a symmetric contribution, $H^0=\Lambda^{-1}M^0$ with $H^0_{EE'}=\delta_{EE'}/(\nu_E\bar\phi_E)+1/\bar s$, which is the Hessian of the ideal mixing free energy~\eref{eq:F} with respect to the enzyme fields (at fixed ratio $\phi_S/\phi_P$).
	Out of equilibrium, the chemotactic part of $M$ adds both symmetric and antisymmetric contributions to $H$.
	In particular, it produces the antisymmetric part $H^a=(H_{AB}-H_{BA})/2$, given by $H^a=[(\Lambda^{-1}\vec m)_A\alpha_B-(\Lambda^{-1}\vec m)_B\alpha_A]/(2K)$. For dilute enzymes,
	it becomes
	\begin{equation}
		H^a\simeq\frac{1}{2K}\left(\frac{d_A\alpha_B}{\bar s-d_A\bar\psi}-\frac{d_B\alpha_A}{\bar s-d_B\bar\psi}\right).
	\end{equation}
	Defining the symmetric coupling  $H^s_{AB}=(H_{AB}+H_{BA})/2$, Equation~\eref{eq:cg} therefore has the structure of the NRCH model~\cite{Saha2020,You2020}, $\partial_t\phi_A=\nabla\cdot\Lambda_{AA}\nabla[\ldots+(H^s_{AB}+H^a)\phi_B]$, $\partial_t\phi_B=\nabla\cdot\Lambda_{BB}\nabla[\ldots+(H^s_{AB}-H^a)\phi_A]$. The nonreciprocal coupling is proportional to the activities, and therefore vanishes at equilibrium.
	For the pc network with balanced activity, $k_A\bar\phi_A=k_B\bar\phi_B$, so that $\bar\psi=0$, we find
	\begin{equation}
		H^a \simeq -\tanh\frac{\dmu}{2}\,\frac{k_Ak_B\left(d_A\bar\phi_A+d_B\bar\phi_B\right)}{(k_A\bar\phi_A+k_B\bar\phi_B)^2},\label{eq:Ha}
	\end{equation}
	 and thus the nonreciprocal coupling is proportional to $\tanh(\dmu/2)$. In the dilute limit, the chemotactic contribution to the coupling is predominantly nonreciprocal when $d_A\alpha_B$ and $d_B\alpha_A$ have opposite signs. For pc mixtures ($\alpha_A\alpha_B<0$) this happens when $d_A$ and $d_B$ have the same sign, and for pp mixtures ($\alpha_A\alpha_B>0$) when they have opposite signs.

	\subsection{Informational entropy production of the coarse-grained theory}

Suppose now that only the enzyme fields and their associated currents are observed. An observer who knows the enzyme mobility $\Lambda$, i.e.\ the enzyme block of the Onsager matrix $L$ evaluated at the local composition, would attribute the observed enzyme currents $\vec J_E$ to effective forces acting on the enzymes alone, $\vec J_E=\sum_{E'}\Lambda_{EE'}\vec X_{E'}$. These forces dissipate $\sum_E\vec J_E\cdot\vec X_E=\vec J_E^{\rm T}\Lambda^{-1}\vec J_E$ per unit volume. This defines the entropy production of the coarse-grained (CG) enzyme dynamics,
\begin{equation}
    \SigCG=\int{\rm d}\vec{x}\;\vec{J}_E^{\rm T}\Lambda^{-1}\vec{J}_E\, ,\label{eq:SigCG}
\end{equation}
measured in the same units as $\Sig$. Here, $\vec J_E$ denotes the actual enzyme currents given by~\eref{eq:J}. In one dimension, for the reflection-symmetric static states considered below, $\vec J_E=0$, so that $\SigCG=0$. In a state travelling with speed $\vel$, $\partial_t\phi_E=-\vel\,\partial_x\phi_E$ implies $J_E=\vel\,\phi_E+C_E$, where $C_E$ is a spatially uniform current determined by the constitutive relation~\eref{eq:J}. Near a drift bifurcation, symmetry under reversal of the direction of motion implies that the currents are of order $\vel$, so that $\SigCG\propto\vel^2$ to leading order.

We note that $\SigCG$ is a lower bound on the true entropy production. With the thermodynamic forces $\vec X_i=-\nabla(\mu_i/\nu_i)$, the fluxes~\eref{eq:J} read $\vec J_i=\sum_jL_{ij}\vec X_j$, and the transport dissipation~\eref{eq:sdiff} is $\sigma_{\rm diff}=\sum_{i,j}\vec X_i\cdot L_{ij}\vec X_j$. The forces can be decomposed as $\vec X=\vec X^{(1)}+\vec X^{(2)}$, with $\vec X^{(1)}$ acting only on the enzymes,
\begin{equation}
    \vec X^{(1)}_E=\sum_{E'}(\Lambda^{-1})_{EE'}\vec J_{E'},\qquad \vec X^{(1)}_S=\vec X^{(1)}_P=0 .
\end{equation}
By construction, $\vec X^{(1)}$ alone generates the full enzyme currents, i.e.\ $\vec J_E = \sum_{E'}\Lambda_{EE'}\vec X^{(1)}_{E'}$, while $\vec X^{(2)}$ generates none, $\sum_jL_{Ej}\vec X^{(2)}_j=0$. The cross terms between $\vec X^{(1)}$ and $\vec X^{(2)}$ in $\sigma_{\rm diff}$ therefore vanish (as $L$ is symmetric), and
\begin{equation}
    \sigma_{\rm diff}=\sigma_{\rm CG}+\sum_{i,j}\vec X^{(2)}_i\cdot L_{ij}\vec X^{(2)}_j\geq\sigma_{\rm CG},
\end{equation}
where $\sigma_{\rm CG}=\vec J_E^{\rm T}\Lambda^{-1}\vec J_E$ is the integrand of~\eref{eq:SigCG}, and the inequality follows from the positive semidefiniteness of $L$. Integrating over space,
\begin{equation}
    \SigCG\leq\Sig_{\rm diff}\leq\Sig .\label{eq:chain}
\end{equation}

$\SigCG$ is the current-based analogue of the deterministic contribution to the informational entropy production rate (IEPR) of NRCH-type field theories~\cite{Nardini2017,Alston2023,Suchanek2023PREb}, corresponding to the contribution $\dot S_B$ derived in Ref.~\cite{Alston2023} for a stochastic NRCH model. We retain here the full enzyme currents, including any spatially uniform contribution, which would be inaccessible to an observer measuring only the enzyme densities. Our deterministic theory corresponds to the limit of high concentrations, i.e.\ of many molecules per correlation volume. At low concentrations, noise should be added to the dynamics. The IEPR then acquires an additional contribution (corresponding to $\dot S_A$ in Ref.~\cite{Alston2023}), which arises purely from fluctuations and is present even in static and homogeneous states~\cite{Alston2023,Suchanek2023PREb}, but is subleading at high concentrations.

	%=====================================================================
	\section{Phase diagrams and morphologies}\label{sec:phase}
	%=====================================================================
	
	\begin{figure}
		\centering
		\includegraphics[width=\textwidth]{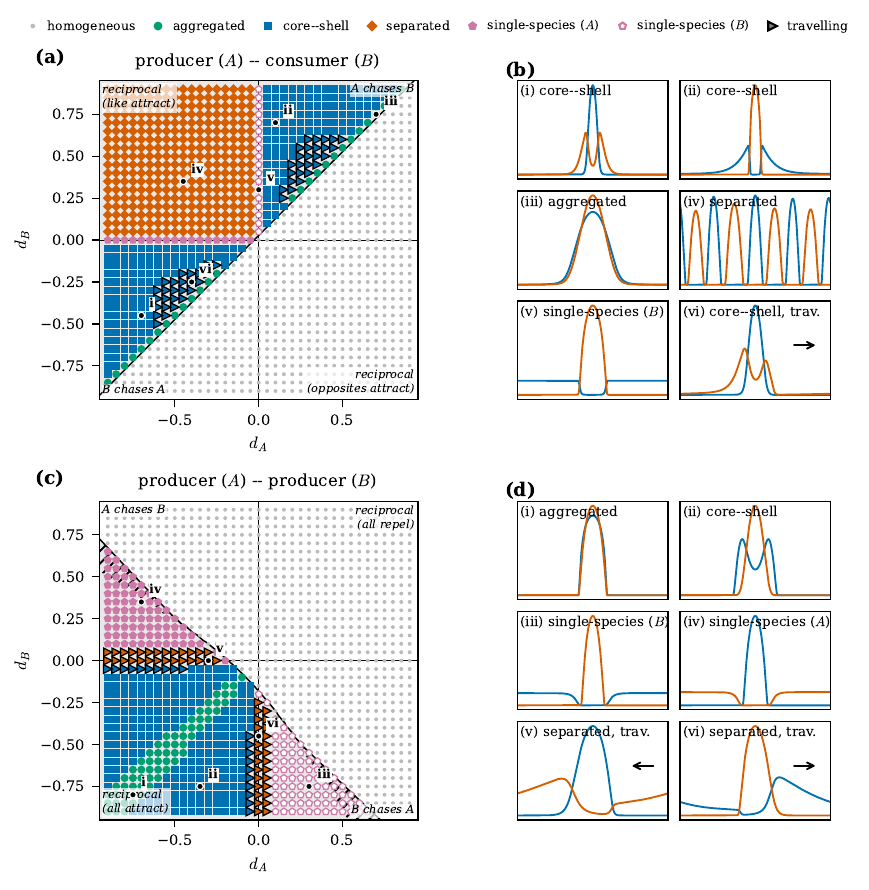}
		\caption{Phase diagrams in the plane of the chemotactic parameters $(d_A,d_B)$ for (a)~producer--consumer and (c)~producer--producer mixtures at low enzyme volume fraction ($\bar\phi_A=\bar\phi_B=0.01$, $\dmu=10$, $L=128$), cf.\ figure~2 of Ref.~\cite{AgudoCanalejo2019}. Symbols show the final state of simulations from random initial conditions ($37\times37$ grid), classified as described in Appendix \ref{app:num}. Black dots with roman numerals mark the states shown in (b,d). The hatched region in (c) corresponds to oscillatory linear instability.  (b,d)~Normalised enzyme profiles $\phi_A/\bar\phi_A$ (blue) and $\phi_B/\bar\phi_B$ (red) of the states marked in (a,c). Arrows indicate the direction of motion for travelling states.}
		\label{fig:pd_dd}
	\end{figure}

	\Fref{fig:pd_dd}(a,c) shows the phase diagrams in the plane of the chemotactic parameters $(d_A,d_B)$ for both reaction networks at low enzyme volume fraction, including both the results of numerical PDE simulations (symbols) and the exact linear stability boundary of the homogeneous state (black lines). As anticipated by the coarse-grained analysis, the diagrams are essentially identical to those of the particle model of Ref.~\cite{AgudoCanalejo2019}, with $d_E$ playing the role of the chemotactic mobility $\mu_E$. In all cases, the simulations agree with the exact linear stability analysis. The quadrants of the $(d_A,d_B)$ plane correspond to the distinct interaction networks between the two species.
	
	For pc mixtures (\fref{fig:pd_dd}(a,b)), the homogeneous state is stable below the line $d_B\simeq d_A$. In particle-based models, this homogeneous phase is known to be populated by active molecules~\cite{Soto2014,AgudoCanalejo2019}. In the top-left quadrant, each enzyme is attracted to its own product and repelled by the other, and the mixture separates into alternating domains of $A$ and $B$ (dense--dense separation). In the two chasing quadrants $d_Ad_B>0$, above the instability line, a self-attracting enzyme is chased by a self-repelling one: the mixture forms aggregates of nontrivial stoichiometry, which in one dimension take the form of core--shell clusters, with the self-attracting species in the core and the chasing species in the shell. These are the only regions of the pc diagram where travelling states appear. Close to $d_A=0$ for $d_B>0$ (and to $d_B=0$ for $d_A<0$), only the self-attracting species clusters while the other one remains dilute and is depleted near the cluster (single-species clusters). The model symmetry $A\leftrightarrow B$, $S\leftrightarrow P$, $d_E\to-d_E$ maps the two chasing quadrants onto each other.
	
	For pp mixtures (\fref{fig:pd_dd}(c,d)), both enzymes produce $P$, and the reciprocal quadrants correspond to all-attractive interactions ($d_A,d_B<0$), leading to collapsed clusters containing both species (either well-mixed or core-shell), and to all-repulsive ($d_A,d_B>0$), which remain homogeneous. In the chasing quadrants $d_Ad_B<0$, a self-attracting species chases after a self-repelling one. The self-attracting species forms a dense cluster while the self-repelling one is expelled from it and depleted in its vicinity (dense--dilute separation), as in Ref.~\cite{AgudoCanalejo2019}. Close to the axes, where the self-attraction of one species is weak, we also find travelling states in which a diffuse cloud of one species is chased by a dense cluster of the other.

	%=====================================================================
	\section{Travelling states and the drift bifurcation}\label{sec:travel}
	%=====================================================================

\begin{figure}
		\centering
		\includegraphics[width=\textwidth]{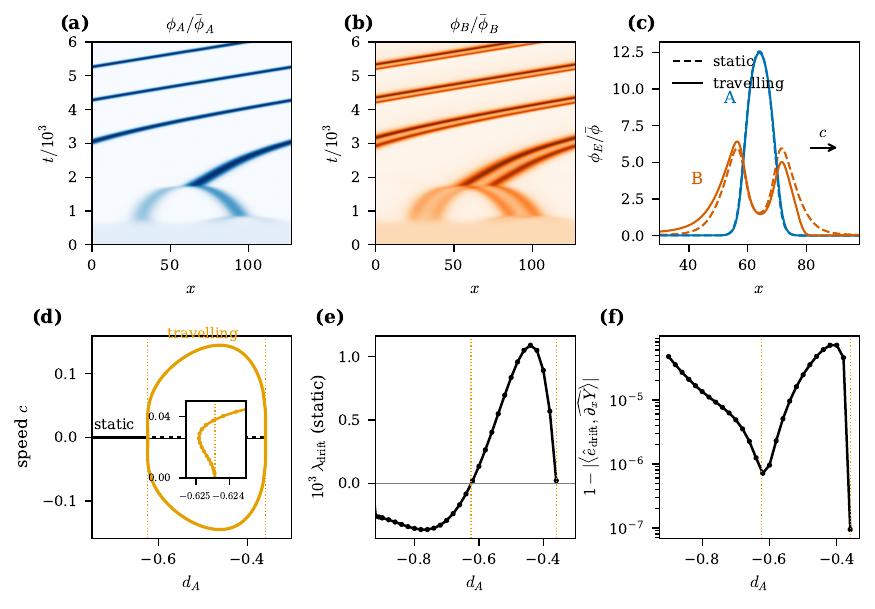}
		\caption{Travelling core--shell clusters and the drift bifurcation (pc, identical enzymes). (a,b)~Kymographs of $\phi_A$ and $\phi_B$ from a random initial condition at $d_A=-0.4$, $d_B=-0.25$: two clusters form, merge at $t\approx1.8\times10^3$, and the resulting asymmetric core--shell cluster initially accelerates until reaching a constant self-propulsion speed (periodic domain). (c)~Steady profiles of the static (dashed, unstable) and travelling (solid) clusters, computed by Newton's method. The travelling cluster moves to the right, with the $B$ shell enhanced at the rear and depleted at the front. (d)~Pitchfork bifurcation diagram: speed $c$ of the travelling branch (both directions) and the static branch ($c=0$, solid where stable, dashed where unstable). Near the thresholds the travelling branch was continued at fixed $c$ down to $c=0.003$ (inset: magnification of the weakly subcritical pitchfork at the lower threshold). Dotted lines in (d--f): the pitchfork points $d_A^*$, i.e.\ the $c\to0$ ends of the travelling branch. (e)~Drift eigenvalue $\lambda_{\rm drift}$ of the static cluster, i.e.\ the leading non-translational eigenvalue with odd parity about the cluster centre. (f)~Coalescence of the drift mode with the translational Goldstone mode $\partial_xY$ at both thresholds: the drift bifurcation is a critical exceptional point. In (c--f) we used $d_B=-0.3$, in (c) $d_A=-0.5$.}
		\label{fig:travel}
	\end{figure}

	In the pc mixture with $d_A,d_B<0$, $A$ is attracted to its own product and self-aggregates, while $B$ is attracted to $A$'s product but removes it, so that $B$ is self-repelling and attracted to $A$, while $A$ is repelled by $B$. This is the chase-and-run interaction network of Ref.~\cite{AgudoCanalejo2019}, and its typical steady state is a core--shell cluster: a dense core of $A$ flanked by a shell of $B$ that consumes the product leaking from the core (\fref{fig:travel}(c)). The mirror-symmetric static cluster is a stationary solution for all parameters, but in a finite window of parameters it is unstable to spontaneous symmetry breaking into a self-propelled cluster that moves at constant speed $c$ with the $B$ shell trailing behind (\fref{fig:travel}(a--c)).
	
	We computed both branches (static-symmetric and travelling-asymmetric) by Newton's method and natural-parameter continuation, together with the spectrum of the linearised dynamics about the static branch. The transition is a drift pitchfork bifurcation~\cite{KrischerMikhailov1994} and shows reentrant behaviour. For $d_B=-0.3$ and varying $d_A$, an eigenvalue $\lambda_{\rm drift}$ associated with an odd (parity-breaking) eigenvector crosses zero at $d_A^*\simeq-0.624$ and again at $d_A^*\simeq-0.359$, and the travelling branch, which reaches a travelling speed $c\simeq0.145$ at $d_A\simeq-0.46$, connects to the static branch at both thresholds (\fref{fig:travel}(d,e)).
    The pitchforks at both ends turn out to be weakly subcritical: the travelling branch first overshoots the threshold, to a fold at $d_A\simeq-0.6249$ ($c\simeq0.026$) and at $d_A\simeq-0.35935$ ($c\simeq0.022$), respectively, before returning to $d_A^*$ as $c\to0$ (inset of \fref{fig:travel}(d)). Stable static and travelling clusters therefore coexist only in very narrow windows  next to the thresholds.
	
	In systems with continuous translational symmetry, a drift pitchfork occurs when the parity-breaking mode becomes degenerate with the Goldstone mode of translations, $\partial_x Y$, where $Y$ denotes the steady profile of all fields. At threshold the two eigenvectors coalesce and the linear operator acquires a Jordan block. This is precisely a critical exceptional point in the sense of Refs.~\cite{Fruchart2021,Suchanek2023PRL}, which for the NRCH model separates static demixed states from travelling waves~\cite{Saha2020,Suchanek2023PREb}. We confirm the coalescence directly: the overlap between the normalised drift eigenvector and $\partial_xY$ approaches unity at both thresholds (\fref{fig:travel}(f)). Thus the static-to-travelling transition of chemically active mixtures belongs to the same class as that of the NRCH model, as expected from the mapping of Sec.~\ref{sec:nrch}.

	%=====================================================================
	\section{Entropy production of static and travelling states}\label{sec:epr}
	%=====================================================================
	
	\subsection{Patterned states dissipate less than homogeneous states}
	
	\begin{figure}
		\centering
		\includegraphics[width=0.75\textwidth]{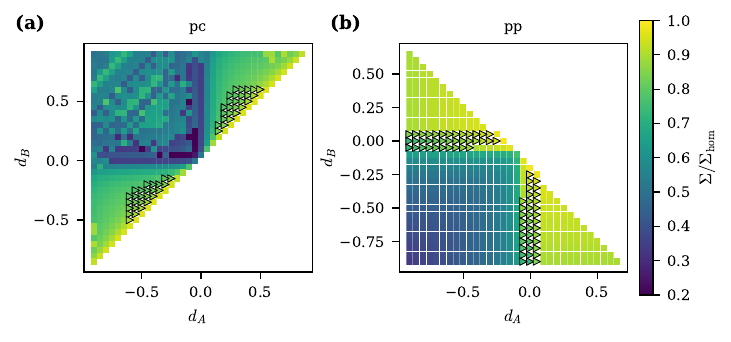}
		\caption{Entropy production of the final states of all patterned simulations in figure~\ref{fig:pd_dd}, normalised by that of the homogeneous state at the same parameters. Triangles: travelling states. Homogeneous final states are left blank.}
		\label{fig:landscape}
	\end{figure}
	
	Because the model is thermodynamically consistent, we can ask how the true entropy production changes between homogeneous and patterned states, both static and travelling. We first note a general trend (\fref{fig:landscape}): every patterned state that we found dissipates less than the homogeneous state at the same parameters, with $\Sigma/\Sigma_{\rm hom}$ ranging from $0.2$ to $0.99$ across all stationary or travelling patterned states of the two phase diagrams. Pattern formation thus always slows down the catalytic cycle in these mixtures. The reason is that the instability is driven by enzymes that are attracted to their own product, i.e.\ that accumulate where their substrate has been depleted. Since the forward catalytic rate $R^+_E\propto\phi_E\phi_{\rm substrate}$ is bilinear, this anticorrelation tends to reduce the total turnover below its homogeneous value. This does not imply a strict minimum-dissipation principle as, during coarsening, we frequently observe $\Sigma(t)$ to increase transiently, for instance during merging events.
	
	\subsection{Travelling states dissipate less than static patterned states}
	
	\begin{figure}
		\centering
		\includegraphics[width=\textwidth]{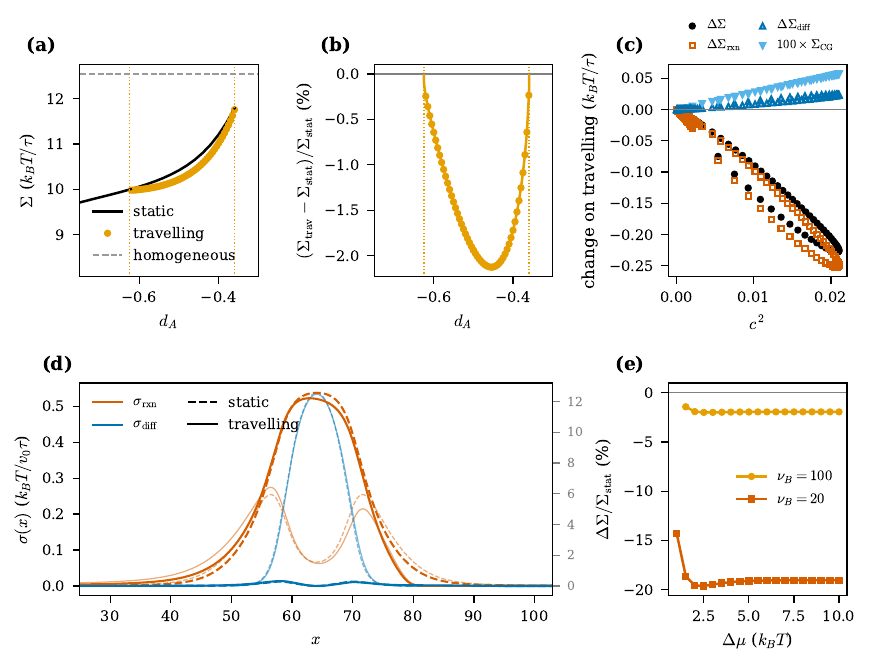}
		\caption{Entropy production of static and travelling clusters (pc, identical enzymes, $d_B=-0.3$). (a)~Total entropy production $\Sigma$ of the static cluster, of the travelling cluster, and of the homogeneous state. (b)~Relative change of $\Sigma$ upon travelling. In (a,b) the travelling branch is continued to $c\to0$ and joins the static branch at the pitchfork points $d_A^*$ (dotted lines, as in \fref{fig:travel}). (c)~Change of the total, reactive and diffusive entropy production upon travelling, and coarse-grained IEPR $\Sigma_{\rm CG}$ (multiplied by 100), versus $c^2$. (d)~Local entropy production densities $\sigma_{\rm rxn}(x)$ and $\sigma_{\rm diff}(x)$ in the static (dashed) and travelling (solid) clusters at $d_A=-0.5$, with the normalized enzyme profiles shown faintly (right axis). (e)~Relative change of $\Sigma$ upon travelling as a function of the fuel drive $\Delta\mu$, for $\nu_B=100$ and $\nu_B=20$ ($d_A=-0.5$).}
		\label{fig:epr}
	\end{figure}
	
	We now ask how the true entropy production changes when a static cluster starts to move. \Fref{fig:epr}(a,b) shows the answer for the case of identical enzymes: the travelling cluster always dissipates \emph{less} than the coexisting static one. The reduction is modest for identical enzymes, at most $\approx2\%$, but it is systematic. We moreover checked that it is discretisation-independent (the difference $\Sigma_{\rm trav}-\Sigma_{\rm stat}=-0.2021$ at $d_A=-0.5$ is identical for $N_x=1000$, 2000 and 4000 grid points).
    As noted above, both the static and the travelling clusters dissipate less than the homogeneous state.
	
	Near the bifurcation, symmetry under $c\to-c$ implies $\Delta \Sigma = \Sigma_{\rm trav}-\Sigma_{\rm stat}=\alpha_\Sigma c^2+O(c^4)$, and indeed the change appears linear at small $c^2$ (\fref{fig:epr}(c)), with $\alpha_\Sigma$ ranging from $-7.4$ near the lower threshold to $-14$ near the upper one. The decomposition into transport and reaction contributions shows where the reduction comes from: the transport dissipation $\Sigma_{\rm diff}$ \emph{increases} on travelling, as one would expect for a moving structure (mostly through the interdiffusion of substrate and product), but the reaction dissipation $\Sigma_{\rm rxn}$ decreases by about ten times more. Locally (\fref{fig:epr}(d)), the reaction dissipation is concentrated in the enzyme-rich core and shell. In the travelling cluster it is reduced at the front, where the $B$ shell is depleted. Since $\Sigma=\dmu\,\mathcal{T}$ in steady state [see \eref{eq:SigW}], a decrease of dissipation is a decrease of catalytic turnover: travelling clusters run the catalytic cycle more slowly.
	
	We note that the relative reduction becomes independent of $\dmu$ for $\dmu\gtrsim2$ (\fref{fig:epr}(e)), because both the dissipation and its change are proportional to the fuel drive at strong driving. The relative reduction decreases at weaker driving, and travelling states eventually disappear (for $\dmu\lesssim1.5$ for $\nu_B=100$).
	
	\subsection{Large reductions for asymmetric enzymes and larger systems}
	
	\begin{figure}
		\centering
		\includegraphics[width=\textwidth]{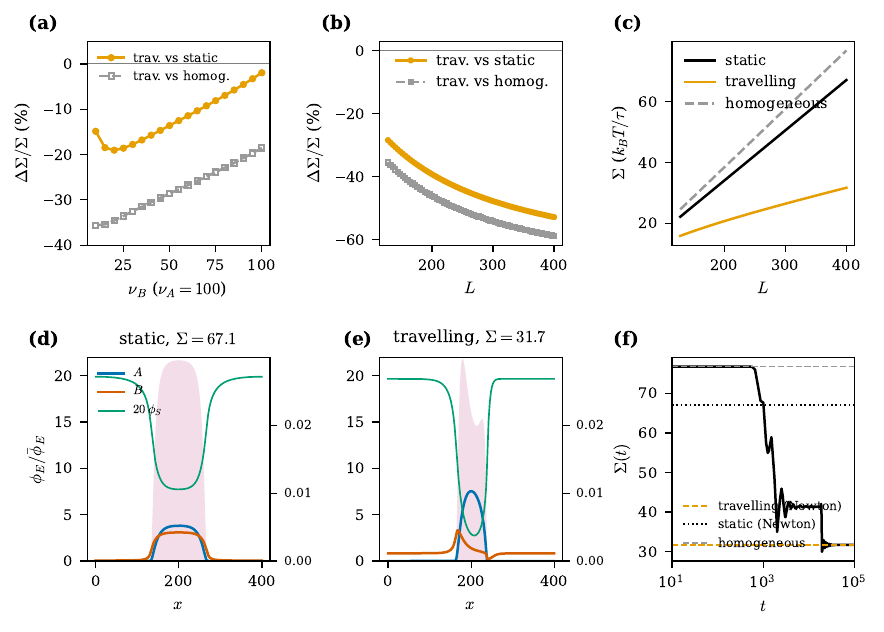}
		\caption{Large reduction of dissipation for asymmetric enzymes and large systems. (a)~Relative difference in $\Sigma$ between the travelling and the static cluster (circles) and between the travelling cluster and the homogeneous state (squares) as a function of the molecular volume $\nu_B$ of enzyme $B$, with $\nu_A=100$ ($d_A=-0.5$, $d_B=-0.3$, $\bar\phi=0.01$, $L=128$). (b,c)~Dependence on system size at an optimised point ($d_A=-0.26$, $d_B=-0.3$, $\bar\phi_A=\bar\phi_B=0.02$, $\nu_B=18$). (d,e)~Static and travelling states at this point for $L=400$: enzyme profiles (normalised by their mean), substrate (green), and the local turnover $R_A(x)$ of enzyme $A$ (shaded, right axis). (f)~Entropy production $\Sigma(t)$ in a simulation from a random initial condition at $L=400$: the system passes through a transient with two travelling clusters before settling into the single travelling cluster predicted by Newton's method (dashed). The static cluster (dotted) is never selected.}
		\label{fig:opt}
	\end{figure}
	
	The reduction in dissipation becomes much stronger when the two enzymes differ in size, and thus in their chemotactic mobility $\nu_Ed_E$ and in their excluded-volume interactions. Decreasing $\nu_B$ at fixed $\nu_A=100$ strengthens the reduction to $\approx19\%$ at $\nu_B\approx20$ (\fref{fig:epr}(e) and \fref{fig:opt}(a)). Optimising over $d_A$, $d_B$, $\bar\phi$ and $\nu_B$ gives reductions of $28\%$ at $L=128$, which grow with system size to $53\%$ at $L=400$ (\fref{fig:opt}(b)).

	The structure of the two states explains the effect (\fref{fig:opt}(c,d,e)). In the static state, the two enzymes form a broad, co-localised domain in which $A$ converts $S$ into $P$ and $B$ immediately converts it back: the catalytic cycle is tightly coupled, and $\Sigma$ approaches the homogeneous value. In the travelling state, chase-and-run motion pulls the two enzymes apart: $A$ forms a compact, dense droplet that runs away from $B$, while most of $B$ is left dispersed behind it at low density.  Nonreciprocal motion thus \emph{decouples} the two halves of the catalytic cycle. In larger systems, the static domain recruits more enzyme into the coupled cycle, whereas the travelling droplet does not, which is why the relative reduction grows with $L$ (\fref{fig:opt}(c)).

    We note that, while the results presented here are obtained from parameter continuation of Newton's method, these travelling states remain the attractors of the dynamics. Dynamical simulations starting from random initial conditions converge to them with $\Sigma(t)$ coinciding with the Newton value of travelling states at long times (\fref{fig:opt}(f)). The static clusters at these parameters are linearly unstable to drift for all $L$ studied. Finally, we note as well that the same phenomenology occurs for producer--producer mixtures, where travelling states (Sec.~\ref{sec:phase}) also dissipate less than the corresponding static states for all the parameters in our simulations.

	\subsection{Informational versus total entropy production}
	
	\begin{figure}
		\centering
		\includegraphics[width=0.78\textwidth]{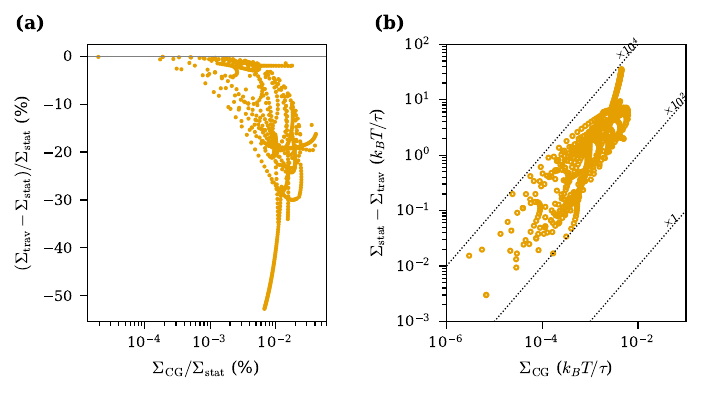}
		\caption{Informational versus total entropy production across all computed pairs of coexisting static and travelling states (871 pairs along 50 continuation paths in $d_A$, $d_B$, $\bar\phi$, $\nu_A$, $\nu_B$, $k_B$, $\dmu$, $D_{BA}$ and $L$). (a)~Relative change of the total entropy production upon travelling versus the coarse-grained IEPR of the enzyme fields, $\Sigma_{\rm CG}$, both normalised by the dissipation of the static state. (b)~Absolute decrease of $\Sigma$ versus $\Sigma_{\rm CG}$. Dotted lines indicate ratios $1$, $10^2$ and $10^4$.}
		\label{fig:iepr}
	\end{figure}
	
	How does the total entropy production compare with the irreversibility of the coarse-grained enzyme fields? For every travelling state we computed the IEPR of the enzyme-only theory, $\Sigma_{\rm CG}$, via \eref{eq:SigCG}. This IEPR vanishes in static states and is positive in travelling states, scaling with the travelling speed $c$ as $c^2$, as found for the NRCH model~\cite{Alston2023,Suchanek2023PREb}.
    \Fref{fig:iepr} compares $\Sigma_{\rm CG}$ with the change of the true entropy production for all 871 pairs of coexisting static and travelling states that we computed in this work, spanning nine different control parameters. In \emph{every} case, the total entropy production decreases upon travelling (by up to $53\%$), while the  IEPR increases. Its magnitude is tiny: $\Sigma_{\rm CG}/\Sigma_{\rm stat}$ ranges from $2\times10^{-7}$ to $4\times10^{-4}$, and the decrease of the total dissipation exceeds the increase of $\Sigma_{\rm CG}$ by a factor between $10^2$ and $8\times10^3$. Even the transport contribution alone, $\Sigma_{\rm diff}$, of which $\Sigma_{\rm CG}$ is a lower bound, increases by one to two orders of magnitude more than $\Sigma_{\rm CG}$, because the substrate and product currents dominate the transport dissipation.
	
	The physical origin of the disparity is clear. The IEPR of the enzyme fields measures the dissipation associated with moving the enzymes through the solvent, which per enzyme is of order $c^2$ times a friction coefficient. The thermodynamic cost of activity, instead, is the free energy $\dmu$ released in each catalytic event times the turnover rate. In our model, as in real enzymes or catalytic colloids, the latter is much larger, and it is the latter that responds most strongly, and here negatively, to the onset of motion.
	
	%=====================================================================
	\section{Discussion}\label{sec:disc}
	%=====================================================================
	
	We have introduced a thermodynamically consistent continuum theory of chemically active mixtures, in which the only source of activity is the free energy $\dmu$ released by chemostatted catalytic reactions, and used it to study the thermodynamics of nonreciprocal pattern formation. Upon eliminating the substrate and product, the enzyme dynamics reduces to a nonreciprocal two-field theory that recovers the instability criterion of the minimal model of Ref.~\cite{AgudoCanalejo2019} and the structure of the NRCH model~\cite{Saha2020,You2020}, with a nonreciprocal coupling $\propto\tanh(\dmu/2)$. The phase diagrams reproduce the phenomenology of chemically interacting particles.
	
	Our central result is that, in this model, the transition from static to self-propelled clusters (which corresponds to a critical exceptional point) \emph{lowers} the total entropy production, in all of the 871 coexisting pairs of states we computed and by up to about one half for asymmetric enzymes in large systems. This stands in contrast to the informational entropy production of the coarse-grained active fields, which, as for the NRCH model~\cite{Alston2023,Suchanek2023PREb}, increases with the square of the travelling speed. We have shown that in our model the IEPR of the enzyme fields is a rigorous lower bound on the true dissipation, but it misses the dominant, chemical contribution entirely. Importantly, we show that the latter can change in the opposite direction upon travelling.
	
	Three general lessons follow. First, in any steady state of a chemically fuelled system the total dissipation equals the drive times the turnover, \eref{eq:SigW}. Whether collective motion increases or decreases the cost of activity is therefore a question about how motion affects the fuel-consuming processes, which is not constrained by symmetry: near a drift pitchfork $\Delta\Sigma=\alpha_\Sigma c^2$, but the sign of $\alpha_\Sigma$ is model dependent. In our two-enzyme cascade, motion separates the enzymes whose cooperation closes the catalytic cycle, and the cost goes down. In systems where e.g.~motion brings active particles to fresh fuel, it could potentially go up. Second, nonreciprocity and dissipation are related, but not proportionally: the nonreciprocal coupling saturates as $\tanh(\dmu/2)$ while the dissipation grows linearly with $\dmu$. Third, irreversibility measured on the slow, observable fields can be a poor proxy, even in sign, for the thermodynamic cost of an active process, echoing related observations in particle models~\cite{Dinelli2023,Pruessner2022,Markovich2021}. Thermodynamically consistent models such as the one presented here make it possible to resolve this cost across scales and processes.

	%\ack{Go here}
	
	%\data{The code used to generate the data in this study (MATLAB solver, continuation and analysis scripts) will be made available at \TODO{repository}.}
	
	\appendix
	
	\section{Numerical scheme and discrete thermodynamics}\label{app:num}
	
	\paragraph{Spatial discretisation.} We discretise the periodic domain into $N_x$ cells of width $\Delta x=L/N_x$ (typically $N_x=1000$ for $L=128$). The volume flux of species $i$ through the face between cells $n$ and $n+1$ is
	\begin{equation}
		J_{i,n+1/2}=-\frac{1}{\Delta x}\sum_{j\neq i}\left(D_{ji}\,\bar\phi_{j,n+1/2}\,\Delta\phi_{i,n+1/2}-D_{ij}\,\bar\phi_{i,n+1/2}\,\Delta\phi_{j,n+1/2}\right),
	\end{equation}
	with $\Delta\phi_{i,n+1/2}=\phi_{i,n+1}-\phi_{i,n}$ and the arithmetic face average $\bar\phi_{i,n+1/2}=(\phi_{i,n+1}+\phi_{i,n})/2$, and $\dot\phi_{i,n}=-(J_{i,n+1/2}-J_{i,n-1/2})/\Delta x+\beta_i\sum_\rho \sigma_\rho R_{\rho,n}$ (with $\beta_E=0$, $\beta_S=-1$, and $\beta_P=1$). Because $\sum_iJ_{i,n+1/2}=0$ identically (by the Onsager relation $D_{ij}\nu_j=D_{ji}\nu_i$), the transport dynamics conserves $\sum_i\phi_i=1$ and each species' mass exactly. The reaction dynamics, in turn, conserves the combined amount of substrate and product exactly.
	
	\paragraph{Discrete thermodynamics.} Defining $F=\Delta x\sum_n\sum_i(\phi_{i,n}/\nu_i)(\mu_{i,n}-1)$, summation by parts gives the exact discrete balance ${\rm d}F/{\rm d}t=-\Sigma_{\rm diff}-\Sigma_{\rm rxn}+\dot W$, with
	\begin{equation}
		\Sigma_{\rm diff}=-\sum_n\sum_i J_{i,n+1/2}\,\frac{\mu_{i,n+1}-\mu_{i,n}}{\nu_i},
	\end{equation}
	and $\Sigma_{\rm rxn}$, $\dot W$ the cell sums of \eref{eq:srxn} and \eref{eq:balance}. The discrete $\Sigma_{\rm diff}$ coincides with the manifestly positive form~\eref{eq:sdiff} up to $O(\Delta x^2)$. In practice, we observed it to be nonnegative at every face to round-off precision ($\geq-2\times10^{-30}$ in all runs), and the balance closes to a relative error below $10^{-13}$ in all simulations.
	
	\paragraph{Time integration.} We integrate with MATLAB's {\tt ode15s} (variable-order numerical differentiation formulas) with an analytical sparse Jacobian, relative tolerance $10^{-6}$ and absolute tolerance $10^{-10}$, enforcing nonnegativity. Initial conditions are homogeneous with independent Gaussian perturbations of relative amplitude $10^{-3}$ in both enzyme fields. Simulations run to $t=10^5$. 
	
	\paragraph{Steady and travelling states.} Steady states with constant shape solve $0=f(Y)+c\,\partial_xY$ in the comoving frame, where $f$ is the discretised right-hand side and $c$ the speed ($c=0$ for static states), together with the mass constraints of $A$ and $B$ (imposed with Lagrange multipliers) and a phase condition fixing the translational invariance. We solve this system by Newton's method with the analytical Jacobian (using centred differences for $\partial_x$), eliminating $\phi_P=1-\phi_A-\phi_B-\phi_S$, and continue solutions in parameters. Linear stability of static states is obtained from the dense spectrum of the reduced Jacobian, and eigenvectors are classified by their parity about the cluster centre.
	
	\paragraph{Classification of morphologies.} Final states of the simulations were classified automatically. States in which the relative standard deviation of both enzyme fields is below $10^{-2}$ are homogeneous. States whose $A$-centroid drifts at constant speed $|c|>2\times10^{-3}$ over the last 20\% of the run, with constant dissipation, are travelling. Runs whose dissipation was still varying (by more than $10^{-3}$ relative over the last 20\% of the run) at $t=10^5$ were continued, where necessary, up to $1.1\times10^8$. All runs thus reach a stationary or uniformly travelling state. The morphology of the patterned states, static or travelling, is assigned from the shape of the enzyme profiles  on the periodic domain. We locate all local maxima and minima of each profile with prominence above $0.2\%$ of its range.
    A maximum is considered significant if it exceeds the background (the median of the profile) by more than $2\%$, and the core of a maximum is the connected region where the profile exceeds half of the maximum above the profile minimum. We say that one species has a \emph{dip} at a point if its value lies below its nearest significant maxima on both sides. A state is a \emph{single-species cluster} if one species has no significant maximum, i.e.\ it is only depleted where the other species clusters. It is \emph{aggregated} if every significant maximum of each species lies in the core of a maximum of the other and neither species has a dip at the maxima of the other. It is \emph{core--shell} if, for one species (the core), the other species (the shell) has a dip at every core maximum and at least two significant maxima between consecutive core maxima, so that each core is flanked by its own shell maxima on both sides. In addition, the core species must still exceed its minimum at these shell maxima (by more than $0.1\%$ of its range), so that the shell overlaps the core.
    All other states are \emph{separated}, i.e.\ the maxima of the two species lie in different domains, in which each species is depleted to its minimum where the other peaks. Among these, states in which one species is nowhere enriched ($\max/{\rm mean}<1.5$, its only maximum being a background plateau) are counted as single-species clusters. Dips shallower than $0.1\%$ of the range, which occur only for flat-topped clusters at the boundary between aggregated and core--shell states, are not counted.
	
	\bibliographystyle{unsrt}
	\bibliography{refs}

@article{AgudoCanalejo2019,
  author = {Agudo-Canalejo, Jaime and Golestanian, Ramin},
  title = {Active Phase Separation in Mixtures of Chemically Interacting Particles},
  journal = {Phys. Rev. Lett.}, volume = {123}, pages = {018101}, year = {2019}}

@article{Saha2020,
  author = {Saha, Suropriya and Agudo-Canalejo, Jaime and Golestanian, Ramin},
  title = {Scalar Active Mixtures: The Nonreciprocal {Cahn-Hilliard} Model},
  journal = {Phys. Rev. X}, volume = {10}, pages = {041009}, year = {2020}}

@article{You2020,
  author = {You, Zhihong and Baskaran, Aparna and Marchetti, M. Cristina},
  title = {Nonreciprocity as a generic route to traveling states},
  journal = {Proc. Natl. Acad. Sci. U.S.A.}, volume = {117}, pages = {19767}, year = {2020}}

@article{Fruchart2021,
  author = {Fruchart, Michel and Hanai, Ryo and Littlewood, Peter B. and Vitelli, Vincenzo},
  title = {Non-reciprocal phase transitions},
  journal = {Nature}, volume = {592}, pages = {363}, year = {2021}}

@article{Ivlev2015,
  author = {Ivlev, A. V. and Bartnick, J. and Heinen, M. and Du, C.-R. and Nosenko, V. and L{\"o}wen, H.},
  title = {Statistical Mechanics where {Newton's} Third Law is Broken},
  journal = {Phys. Rev. X}, volume = {5}, pages = {011035}, year = {2015}}

@article{Soto2014,
  author = {Soto, Rodrigo and Golestanian, Ramin},
  title = {Self-Assembly of Catalytically Active Colloidal Molecules: Tailoring Activity Through Surface Chemistry},
  journal = {Phys. Rev. Lett.}, volume = {112}, pages = {068301}, year = {2014}}

@incollection{Golestanian2019Les,
  author = {Golestanian, Ramin},
  title = {Phoretic Active Matter},
  booktitle = {Active Matter and Nonequilibrium Statistical Physics: Lecture Notes of the Les Houches Summer School},
  publisher = {Oxford University Press}, year = {2022}, note = {arXiv:1909.03747}}

@article{Zhao2018,
  author = {Zhao, X. and Palacci, H. and Yadav, V. and Spiering, M. M. and Gilson, M. K. and Butler, P. J. and Hess, H. and Benkovic, S. J. and Sen, A.},
  title = {Substrate-driven chemotactic assembly in an enzyme cascade},
  journal = {Nat. Chem.}, volume = {10}, pages = {311}, year = {2018}}

@article{OuazanReboul2021,
  author = {Ouazan-Reboul, Vincent and Agudo-Canalejo, Jaime and Golestanian, Ramin},
  title = {Non-equilibrium phase separation in mixtures of catalytically active particles: size dispersity and screening effects},
  journal = {Eur. Phys. J. E}, volume = {44}, pages = {113}, year = {2021}, doi = {10.1140/epje/s10189-021-00118-6}}

@article{Ouazan2023,
  author = {Ouazan-Reboul, Vincent and Agudo-Canalejo, Jaime and Golestanian, Ramin},
  title = {Self-organization of primitive metabolic cycles due to non-reciprocal interactions},
  journal = {Nat. Commun.}, volume = {14}, pages = {4496}, year = {2023}}

@article{Cotton2022,
  author = {Cotton, Matthew W. and Golestanian, Ramin and Agudo-Canalejo, Jaime},
  title = {Catalysis-induced phase separation and autoregulation of enzymatic activity},
  journal = {Phys. Rev. Lett.}, volume = {129}, pages = {158101}, year = {2022}}

@article{FrohoffHulsmann2021,
  author = {Frohoff-H{\"u}lsmann, Tobias and Wrembel, Jana and Thiele, Uwe},
  title = {Suppression of coarsening and emergence of oscillatory behavior in a {Cahn-Hilliard} model with nonvariational coupling},
  journal = {Phys. Rev. E}, volume = {103}, pages = {042602}, year = {2021}}

@article{FrohoffHulsmann2023,
  author = {Frohoff-H{\"u}lsmann, Tobias and Thiele, Uwe},
  title = {Nonreciprocal {Cahn-Hilliard} Model Emerges as a Universal Amplitude Equation},
  journal = {Phys. Rev. Lett.}, volume = {131}, pages = {107201}, year = {2023}}

@article{Alston2023,
  author = {Alston, Henry and Cocconi, Luca and Bertrand, Thibault},
  title = {Irreversibility across a Nonreciprocal {PT}-Symmetry-Breaking Phase Transition},
  journal = {Phys. Rev. Lett.}, volume = {131}, pages = {258301}, year = {2023}}

@article{Suchanek2023PRL,
  author = {Suchanek, Thomas and Kroy, Klaus and Loos, Sarah A. M.},
  title = {Irreversible Mesoscale Fluctuations Herald the Emergence of Dynamical Phases},
  journal = {Phys. Rev. Lett.}, volume = {131}, pages = {258302}, year = {2023}}

@article{Suchanek2023PREa,
  author = {Suchanek, Thomas and Kroy, Klaus and Loos, Sarah A. M.},
  title = {Time-reversal and parity-time symmetry breaking in non-{Hermitian} field theories},
  journal = {Phys. Rev. E}, volume = {108}, pages = {064123}, year = {2023}}

@article{Suchanek2023PREb,
  author = {Suchanek, Thomas and Kroy, Klaus and Loos, Sarah A. M.},
  title = {Entropy production in the nonreciprocal {Cahn-Hilliard} model},
  journal = {Phys. Rev. E}, volume = {108}, pages = {064610}, year = {2023}}

@article{Nardini2017,
  author = {Nardini, Cesare and Fodor, {\'E}tienne and Tjhung, Elsen and van Wijland, Fr{\'e}d{\'e}ric and Tailleur, Julien and Cates, Michael E.},
  title = {Entropy Production in Field Theories without Time-Reversal Symmetry: Quantifying the Non-Equilibrium Character of Active Matter},
  journal = {Phys. Rev. X}, volume = {7}, pages = {021007}, year = {2017}}

@article{Markovich2021,
  author = {Markovich, Tomer and Fodor, {\'E}tienne and Tjhung, Elsen and Cates, Michael E.},
  title = {Thermodynamics of Active Field Theories: Energetic Cost of Coupling to Reservoirs},
  journal = {Phys. Rev. X}, volume = {11}, pages = {021057}, year = {2021}}

@misc{Pruessner2022,
  author = {Pruessner, Gunnar and Garcia-Millan, Rosalba},
  title = {Field theories of active particle systems and their entropy production},
  year = {2022}, note = {arXiv:2211.11906}}

@article{Dinelli2023,
  author = {Dinelli, Alessandro and O'Byrne, J{\'e}r{\'e}my and Curatolo, Agnese and Zhao, Yongfeng and Sollich, Peter and Tailleur, Julien},
  title = {Non-reciprocity across scales in active mixtures},
  journal = {Nat. Commun.}, volume = {14}, pages = {7035}, year = {2023}}

@article{Falasco2018,
  author = {Falasco, Gianmaria and Rao, Riccardo and Esposito, Massimiliano},
  title = {Information Thermodynamics of {Turing} Patterns},
  journal = {Phys. Rev. Lett.}, volume = {121}, pages = {108301}, year = {2018}}

@article{KrischerMikhailov1994,
  author = {Krischer, Katharina and Mikhailov, Alexander},
  title = {Bifurcation to traveling spots in reaction-diffusion systems},
  journal = {Phys. Rev. Lett.}, volume = {73}, pages = {3165}, year = {1994}}

@article{Kehr1989, author={Kehr, K. W. and Binder, K. and Reulein, S. M.}, title={Mobility, interdiffusion, and tracer diffusion in lattice-gas models of two-component alloys}, journal={Phys. Rev. B}, volume={39}, pages={4891--4910}, year={1989}, doi={10.1103/PhysRevB.39.4891}}

@article{Burger2010, author={Burger, Martin and Di Francesco, Marco and Pietschmann, Jan-Frederik and Schlake, B{\"a}rbel}, title={Nonlinear Cross-Diffusion with Size Exclusion}, journal={SIAM J. Math. Anal.}, volume={42}, pages={2842--2871}, year={2010}, doi={10.1137/100783674}}

@article{Hopf2022, author={Hopf, Katharina and Burger, Martin}, title={On multi-species diffusion with size exclusion}, journal={Nonlinear Anal.}, volume={224}, pages={113092}, year={2022}, doi={10.1016/j.na.2022.113092}}

@article{Noureen2023, author={Noureen, Shahzeb Raja and Owen, Jennifer P. and Mort, Richard L. and Yates, Christian A.}, title={Swapping in lattice-based cell migration models}, journal={Phys. Rev. E}, volume={107}, pages={044402}, year={2023}, doi={10.1103/PhysRevE.107.044402}}

@article{Rao2016, author={Rao, Riccardo and Esposito, Massimiliano}, title={Nonequilibrium Thermodynamics of Chemical Reaction Networks: Wisdom from Stochastic Thermodynamics}, journal={Phys. Rev. X}, volume={6}, pages={041064}, year={2016}, doi={10.1103/PhysRevX.6.041064}}

@article{Avanzini2024, author={Avanzini, Francesco and Aslyamov, Timur and Fodor, {\'E}tienne and Esposito, Massimiliano}, title={Nonequilibrium thermodynamics of non-ideal reaction--diffusion systems: Implications for active self-organization}, journal={J. Chem. Phys.}, volume={161}, pages={174108}, year={2024}, doi={10.1063/5.0231520}}

@book{Hill1989, author={Hill, Terrell L.}, title={Free Energy Transduction and Biochemical Cycle Kinetics}, publisher={Springer}, address={New York}, year={1989}, doi={10.1007/978-1-4612-3558-3}}

@article{Schnakenberg1976, author={Schnakenberg, J.}, title={Network theory of microscopic and macroscopic behavior of master equation systems}, journal={Rev. Mod. Phys.}, volume={48}, pages={571--585}, year={1976}, doi={10.1103/RevModPhys.48.571}}

@article{Weyer2023, author={Weyer, Henrik and Brauns, Fridtjof and Frey, Erwin}, title={Coarsening and wavelength selection far from equilibrium: A unifying framework based on singular perturbation theory}, journal={Phys. Rev. E}, volume={108}, pages={064202}, year={2023}, doi={10.1103/PhysRevE.108.064202}}

@article{Tucci2024, author={Tucci, Gennaro and Golestanian, Ramin and Saha, Suropriya}, title={Nonreciprocal collective dynamics in a mixture of phoretic {Janus} colloids}, journal={New J. Phys.}, volume={26}, pages={073006}, year={2024}, doi={10.1088/1367-2630/ad50ff}}

@article{Robinson2025, author={Robinson, Joshua F. and Machon, Thomas and Speck, Thomas}, title={Universal limiting behavior of reaction-diffusion systems with conservation laws}, journal={Phys. Rev. E}, volume={111}, pages={065417}, year={2025}, doi={10.1103/1bdc-1bjb}}

@article{Meyberg2026, author={Meyberg, Ellen and Robinson, Joshua F. and Speck, Thomas}, title={Impact of currents on non-equilibrium coexistence in chemically driven mixtures}, journal={J. Chem. Phys.}, volume={165}, pages={044118}, year={2026}, doi={10.1063/5.0336459}}

@article{Rasshofer2026, author={Ra{\ss}hofer, Florian and Frey, Erwin}, title={Non-equilibrium phase coexistence in conserved chemically active mixtures}, journal={arXiv:2603.17690}, year={2026}, note={preprint}}

@article{Ilker2026, author={Ilker, Efe and Laxhuber, Kathrin and Joanny, Jean-Fran{\c{c}}ois and J{\"u}licher, Frank}, title={Hydrodynamic theory of chemically active emulsions}, journal={arXiv:2604.17539}, year={2026}, note={preprint}}

@article{Pisegna2026, author={Pisegna, Giulia and Golestanian, Ramin}, title={Active phase separation from concentration-dependent diffusion in chemical networks}, journal={arXiv:2610.30958}, year={2026}, note={preprint}}
	
\end{document}